\documentclass{IEEEtran}
\usepackage{cite}
\usepackage{amsmath,amssymb,graphicx,booktabs,xcolor,tikz}
\usepackage{microtype}
\usepackage{balance}
\usepackage[unicode,hidelinks]{hyperref}

\newtheorem{theorem}{Theorem}

\newtheorem{lemma}{Lemma}
\newtheorem{remark}{Remark}
\newcommand{\RR}{\mathbb{R}}
\newcommand{\A}{\mathcal A_{\mathrm{cl}}}
\newcommand{\Aq}{\mathcal A_0}
\newcommand{\Bq}{\mathcal B_0}
\newcommand{\Cq}{\mathcal C_0}
\newcommand{\LL}{\mathcal L}
\newcommand{\E}{\mathbb E}
\newcommand{\N}{\mathcal N}
\newcommand{\Uhat}{\widehat U}
\newcommand{\trp}{^{\mathsf T}}
\newcommand{\bmat}[1]{\begin{bmatrix}#1\end{bmatrix}}
\DeclareMathOperator{\diag}{diag}
\DeclareMathOperator{\col}{col}

\begin{document}
\hypersetup{pdftitle={A Hidden Path: Stabilising MPPI via Warm Starts},pdfauthor={Yunda Yan}}
\title{A Hidden Path: Stabilising MPPI via Warm Starts}
\author{Yunda Yan, \IEEEmembership{Senior Member, IEEE}
\thanks{Yunda Yan is with the Department of Computer Science, University College London, WC1E 6BT, London, U.K. (e-mail: yunda.yan@ucl.ac.uk).}
}

\maketitle

\begin{abstract}
In model predictive path integral control (MPPI), the warm
start maps the updated control plan to the next sampling
mean. We show how to stabilise the closed loop by
designing the gain on this \textit{hidden feedback path} while
keeping the prediction horizon, sampling covariance and
temperature fixed. For unconstrained linear quadratic problems,
we derive the joint dynamics of the plant state and the sampling
mean in the infinite-sample limit. This yields a static
output-feedback formulation and a linear matrix inequality
for synthesising stabilising gains. For finite samples, we
bound the probability of leaving a prescribed Lyapunov
sublevel set over a fixed horizon. The bound scales inversely
with the number of samples per step. In two numerical examples, warm-start design alone
stabilises the nominal closed loop even when all five
conventional initialisation strategies fail.
\end{abstract}


\section{Introduction}
\begin{figure*}[!t]
    \centering
    \includegraphics[width=\textwidth]{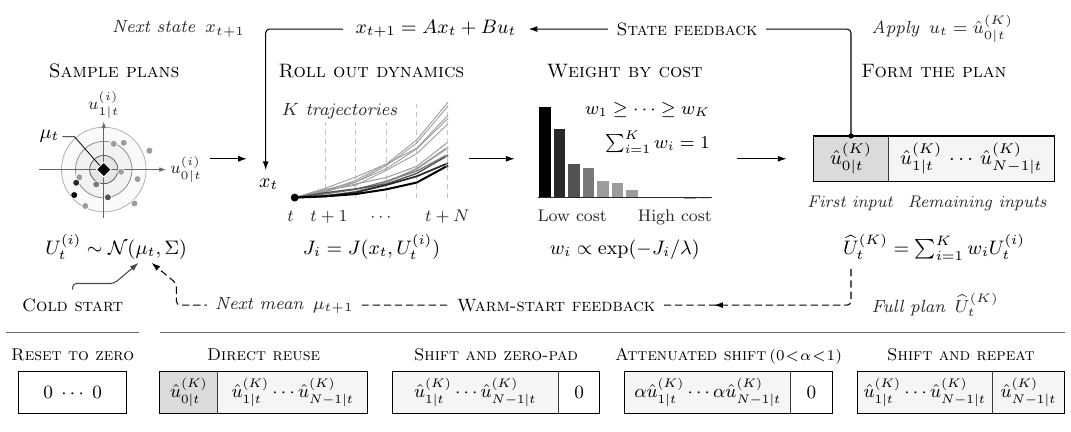}\par
    \begingroup
    \setlength{\unitlength}{\dimexpr\linewidth/516\relax}%
    \footnotesize
\begin{picture}(516,10)
    \put(35,5){\makebox(0,0){Lei \emph{et al.}~\cite{lei}}}
    \put(127,5){\makebox(0,0){Gao \emph{et al.}~\cite{gao2026timestep}}}
    \put(239,5){\makebox(0,0){Williams \emph{et al.}~\cite{williams2018itmpc},
        Ito \emph{et al.}~\cite{ito}}}
    \put(351,5){\makebox(0,0){Adapted from Nakka~\cite{nakka}}}
    \put(463,5){\makebox(0,0){Pezzato \emph{et al.}~\cite{pezzato}}}
\end{picture}\par
    \endgroup
\caption{Two feedback paths in MPPI.
The \emph{explicit state-feedback path} (solid line)
uses the measured state \(x_{t+1}\) to initialise
the next \(K\) rollouts.
The \emph{implicit warm-start feedback path} (dashed line)
feeds the weighted control plan \(\Uhat_t^{(K)}\) back
through the next sampling mean \(\mu_{t+1}\). The
weights are shown in decreasing order.}
    \label{fig:mppi_warm_start}
\end{figure*}

Model predictive path integral control (MPPI) has emerged as
a practical sampling-based approach to model predictive
control (MPC) in robotics~\cite{williams2018itmpc}.
As illustrated in Fig.~\ref{fig:mppi_warm_start}, at each
control step \(t\), MPPI samples \(K\) control sequences
and predicts the corresponding trajectories from the
measured state \(x_t\). It assigns greater weight to
lower-cost trajectories and averages the sampled sequences
to obtain the updated plan \(\Uhat_t^{(K)}\).
Only the first input \(u_t\) is applied to the plant.
The updated plan can then initialise the next sampling
distribution through a \emph{warm start}.
MPPI has been successfully applied to aggressive
driving~\cite{williams2018itmpc},
 manipulation~\cite{pezzato} and
rocket landing~\cite{gao2026timestep}.

Despite these applications, closed-loop stability
guarantees for MPPI remain limited.
For quadratic costs, Yi \emph{et al.}~\cite{yi2024covo}
analyse the contraction of the open-loop control
sequence towards its optimum under a single MPPI
update and exploit this property to optimise the
sampling covariance.
However, convergence towards the optimal open-loop
control sequence does not, in general, guarantee
closed-loop stability.
Regarding closed-loop stability, Yoon and
Kim~\cite{yoon} derive finite-horizon bounds on
practical stability for linear systems with additive
disturbances under a bounded shift-based warm start.
Lei \emph{et al.}~\cite{lei} establish semiglobal
practical recurrence for finite-sample MPPI with
a prescribed sampling prior and no terminal constraints.
Ito \emph{et al.}~\cite{ito} augment the plant state
with the sampling mean and analyse how the sampling
covariance affects closed-loop stability under the
classical \emph{shift and zero-pad} rule.
These stability analyses take the initialisation
scheme as given.
This observation motivates the central question
of this paper.
\emph{Can we stabilise the MPPI closed loop through
warm-start design alone, while keeping the prediction
horizon, sampling covariance and temperature fixed?}

To see why this question arises, consider first classical
deterministic MPC. When the optimisation problem is solved
exactly and the optimal first input is unique, a warm start
can speed up computation without altering the feedback law.
Warm starts are therefore typically omitted from classical
MPC stability analysis.
With limited solver iterations, however, warm starts
can affect closed-loop dynamics~\cite{schulze2021admm}. The MPPI formulation considered here uses the Gaussian
sampling distribution as the prior in the control update.
Since the warm start determines its mean \(\mu_t\),
different warm starts can produce different control inputs
at the same plant state, even in the infinite-sample limit.
The previous control plan thus influences future control
actions through the sampling mean, establishing an additional
feedback path alongside the conventional state feedback,
as illustrated in Fig.~\ref{fig:mppi_warm_start}.
We refer to this mechanism as a \emph{hidden feedback path},
whose role in shaping closed-loop stability remains largely
unexplored.

The bottom row of Fig.~\ref{fig:mppi_warm_start} illustrates
four common warm starts alongside a cold start for comparison. A \emph{cold start} resets the sampling mean to a
prescribed constant at each control step, thereby
opening the warm-start feedback loop while preserving
the state-feedback loop. We consider the zero-mean
case, as in~\cite[Sec.~4]{lei}. \emph{Direct reuse} retains the entire updated control
plan without shifting it~\cite[Alg.~1]{gao2026timestep}. \emph{Shift and zero-pad} shifts the unused control
inputs forward by one step and appends
zero~\cite{williams2018itmpc,ito}. The \emph{attenuated shift} scales all retained inputs
by a factor \(0<\alpha<1\), combining the attenuation
mechanism in~\cite[Eq.~(34)]{nakka} with zero padding. \emph{Shift and repeat} shifts the unused control
inputs forward and repeats the final
input~\cite[Alg.~1]{pezzato}. All five initialisation strategies admit the unified form
\begin{equation}
    \mu_{t+1}=W\Uhat_t^{(K)},\qquad W\in\RR^{d\times d},
    \label{eq:warm_start}
\end{equation}
where \(d=mN\), \(m\) is the input dimension and \(N\)
the prediction horizon. Table~\ref{tab:warm_start} gives
the \(m\times m\) blocks \(W_{ij}\) of the \emph{warm-start
matrix} \(W\), indexed from zero.

\begin{table}[!t]
  \caption{Block Structure of the Warm-Start Matrix \(W\)}
  \label{tab:warm_start}
  \centering
  \small
  \setlength{\tabcolsep}{0pt}
  \renewcommand{\arraystretch}{1.19}
  \newcommand{\wszero}{\textcolor[gray]{0.38}{\(0\)}}
  \newcommand{\wshead}[2]{%
    \makebox[#1\columnwidth]{\footnotesize\bfseries #2}}
  \begin{tabular}{@{}lccc@{}}
    \toprule
    \makebox[.33\columnwidth][l]{%
      \raisebox{-6pt}[0pt][0pt]{\footnotesize\bfseries Strategy}}
      & \wshead{.20}{Diagonal} & \wshead{.24}{Superdiagonal} & \wshead{.23}{Final block} \\
      & \(W_{k,k}\) & \(W_{k,k+1}\) & \(W_{N-1,N-1}\) \\
    \midrule
    Cold start         & \wszero & \wszero         & \wszero \\
    \cmidrule[.25pt]{1-4}
    Direct reuse       & \(I_m\) & \wszero         & \(I_m\) \\
    Shift and zero-pad & \wszero & \(I_m\)         & \wszero \\
    Attenuated shift   & \wszero & \(\alpha I_m\)  & \wszero \\
    Shift and repeat   & \wszero & \(I_m\)         & \(I_m\) \\
    \bottomrule
  \end{tabular}\par
  \vspace{4pt}
  \footnotesize
  \noindent\makebox[\columnwidth][s]{%
    \(k=0,\ldots,N-2\), \(\;0<\alpha<1\).\hfill All other blocks are zero.}
\end{table}

Our key insight is that \(W\) acts as a feedback gain
along the hidden path in Fig.~\ref{fig:mppi_warm_start}.
This turns warm-start design into a feedback
stabilisation problem.
To the best of our knowledge, this is the first work
to synthesise stabilising warm-start gains for MPPI
while keeping the prediction horizon, sampling
covariance and temperature fixed.

Building on this insight, we study standard MPPI for
unconstrained linear quadratic problems. In the
infinite-sample limit, we derive the joint dynamics of the
plant state and sampling mean, which define the
nominal closed loop. We formulate warm-start design
as a static output-feedback problem and derive a linear
matrix inequality (LMI) for computing a stabilising gain.
For a nominally stable closed loop, we analyse sampling
error propagation and bound the probability of leaving
a prescribed Lyapunov sublevel set
over a finite horizon. In both examples, changing \(W\)
alone stabilises the nominal loop when all five rules in
Table~\ref{tab:warm_start} fail. At a fixed sampling budget,
the gain minimising the nominal spectral radius need not
minimise the observed exit frequency.

\emph{Notation.}
The operator \(\col\) stacks its arguments vertically,
\(\diag\) forms a block diagonal matrix and \(\otimes\) denotes
the Kronecker product. We write \(I_r\) for the identity of
order \(r\), \(\rho\) for spectral radius and \(\|\cdot\|_2\)
for the Euclidean norm or its induced matrix norm.
For a real symmetric matrix \(P\), \(P\succ0\) and
\(P\succeq0\) denote positive definiteness and positive
semidefiniteness, respectively. We use \((\cdot)\trp\) for transpose,
\(\E\) for expectation and \(\Pr\) for probability.
We write \(\N(\mu,\Sigma)\) for a Gaussian law with
mean \(\mu\) and covariance \(\Sigma\), and a.s.\ for
almost surely.

\section{Warm Starts as Feedback}
\label{sec:update}
Under~\eqref{eq:warm_start}, the sampling mean \(\mu_t\)
carries information from the previous plan. To see how this
memory affects the applied input, we first compute the MPPI
update at a given pair \((x_t,\mu_t)\). We use one update
per control step and fix \(N\), the sampling covariance
\(\Sigma\in\RR^{d\times d}\), \(\Sigma\succ0\), and the
temperature \(\lambda>0\).

\subsection{Linear Quadratic Setting}
Consider the unconstrained discrete-time plant
\begin{equation}
    x_{t+1}=Ax_t+Bu_t,
    \qquad x_t\in\RR^n,\quad u_t\in\RR^m,
    \label{eq:plant}
\end{equation}
with \(A\in\RR^{n\times n}\) and \(B\in\RR^{n\times m}\).
The subscript \(k|t\) refers to the prediction for time
\(t+k\) made at \(t\). For an input plan
\(U=\col(u_{0|t},\ldots,u_{N-1|t})\in\RR^d\), set
\(x_{0|t}=x_t\) and \(x_{k+1|t}=Ax_{k|t}+Bu_{k|t}\)
for \(0\le k<N\). The cost is
\begin{equation}
\begin{aligned}
 J(x_t,U)={}&x_{N|t}\trp P_Nx_{N|t}+\sum_{k=0}^{N-1}\bigl(x_{k|t}\trp Qx_{k|t}
                        +u_{k|t}\trp Ru_{k|t}\bigr),
\end{aligned}
\label{eq:cost}
\end{equation}
where \(Q,P_N\succeq0\) and \(R\succ0\). Stacking the states
\(x_{1|t},\ldots,x_{N|t}\) gives \(\mathcal F x_t+\mathcal G U\),
where \(\mathcal F_k=A^k\) and
\(\mathcal G_{kj}=A^{k-1-j}B\) for \(0\le j<k\le N\), with all
other blocks zero. With \(\bar Q=\diag(I_{N-1}\otimes Q,P_N)\), we obtain
\begin{equation}
\begin{aligned}
 J(x_t,U)&=U\trp H U+2U\trp F x_t+c(x_t),\\
 H&=\mathcal G\trp\bar Q\mathcal G+I_N\otimes R\succ0,~F=\mathcal G\trp\bar Q\mathcal F .
\end{aligned}\label{eq:cond}
\end{equation}
The term \(c(x_t)\) is independent of \(U\). The unique optimal
plan is \(U^\star(x_t)=-\LL x_t\), where \(\LL=H^{-1}F\).

\subsection{Dependence on the Sampling Mean}
At step \(t\), draw \(K\ge1\) independent plans \(U_t^{(i)}\)
from the Gaussian density \(p_t=\N(\mu_t,\Sigma)\).
Let \(E_k\in\RR^{m\times d}\) select input block \(k\)
for \(0\le k<N\), so \(E_k U=u_{k|t}\) and
\(E_kU_t^{(i)}=u_{k|t}^{(i)}\). For \(i=1,\ldots,K\),
set \(J_i=J(x_t,U_t^{(i)})\). MPPI computes
\begin{equation}
\begin{aligned}
 w_i&=\frac{\exp(-J_i/\lambda)}
             {\sum_{j=1}^K\exp(-J_j/\lambda)},\\
 \Uhat_t^{(K)}&=\sum_{i=1}^K w_i U_t^{(i)},\qquad
 u_t=E_0\Uhat_t^{(K)} .
\end{aligned}
\label{eq:sample}
\end{equation}
Here \(\hat u_{k|t}^{(K)}=E_k\Uhat_t^{(K)}\) is the
\(k\)th block of the sampled update, numbered from zero.
Only \(\hat u_{0|t}^{(K)}\) reaches the plant. The entire plan enters
the warm-start rule~\eqref{eq:warm_start}, then determines
the next sampling mean \(\mu_{t+1}\). 

To isolate the effect of the sampling mean from sampling
error, we first consider the infinite-sample limit at
fixed \((x_t,\mu_t)\).
Since the unnormalised weights lie in \((0,1]\) and
\(p_t\) has a finite first moment, the strong law of
large numbers yields
\begin{equation}
\begin{aligned}
    \Uhat_t^{(K)}
    &\xrightarrow[K\to\infty]{\mathrm{a.s.}}
    \Uhat_t=\E_{\pi_t}[U],\\
    \pi_t(U)
    &=Z_t^{-1}e^{-J(x_t,U)/\lambda}p_t(U),\\
    Z_t
    &=\E_{p_t}\!\left[e^{-J(x_t,U)/\lambda}\right].
\end{aligned}
\label{eq:target}
\end{equation}
Crucially, the sampling distribution \(p_t\) also serves
as the prior in the target density \(\pi_t\).
The warm start can therefore influence the limiting
control plan through \(\mu_t\), even in the absence of
sampling error.
Correcting the importance weights to a fixed prior
would remove this dependence. This also explains why a cold start opens the implicit
feedback loop in Fig.~\ref{fig:mppi_warm_start}.

Substitution of~\eqref{eq:cond} into~\eqref{eq:target} gives
\(-2\log\pi_t(U)=U\trp M U-2U\trp b_t+\mathrm{const}\), with
\[
 M=\Sigma^{-1}+\tfrac{2}{\lambda}H,\qquad
 b_t=\Sigma^{-1}\mu_t-\tfrac{2}{\lambda}Fx_t .
\]
The matrix \(M\) is positive definite.  Completing the square yields \(\pi_t=\N(M^{-1}b_t,M^{-1})\).
Its mean separates into
a state term and a memory term,
\begin{equation}
\begin{aligned}
 \Uhat_t&=-\Lambda x_t+\Gamma\mu_t,\\
 \Gamma&=M^{-1}\Sigma^{-1}=(I_d+\tfrac{2}{\lambda}\Sigma H)^{-1},\\
 \Lambda&=\tfrac{2}{\lambda}M^{-1}F=(I_d-\Gamma)\LL .
\end{aligned}\label{eq:update}
\end{equation}
Write \(\hat u_{k|t}=E_k\Uhat_t\) for the blocks of this
nominal plan. The applied input is
\begin{equation}
 u_t=\hat u_{0|t}=-E_0\Lambda x_t+E_0\Gamma\mu_t .
 \label{eq:control_law}
\end{equation}
Since \(\Gamma\) is nonsingular, \(E_0\Gamma\) has full row
rank. Thus the sampling mean still influences the input
with infinitely many samples. 

\subsection{Augmented Closed-Loop Dynamics}
Let \(G=BE_0\) and \(z_t=\col(x_t,\mu_t)\in\RR^{n+d}\).
The two paths in Fig.~\ref{fig:mppi_warm_start} give
\(x_{t+1}=Ax_t+G\Uhat_t\) and \(\mu_{t+1}=W\Uhat_t\).
Substituting~\eqref{eq:update} yields
\begin{equation}
\begin{aligned}
 z_{t+1}&=\A(W)z_t,\\
 \A(W)&=\bmat{A-G\Lambda & G\Gamma\\-W\Lambda&W\Gamma}.
\end{aligned}\label{eq:acl}
\end{equation}
A cold start sets \(W=0\), leaving the plant dynamics
\(x_{t+1}=(A-G\Lambda)x_t\) for \(\mu_0=0\).
Substituting any other gain
from Table~\ref{tab:warm_start} changes only the lower block
row of~\eqref{eq:acl}.

\begin{remark}\label{rem:delay}
\normalfont
To illustrate how the warm-start gain affects the applied
input, consider two gains \(W_a\) and \(W_b\) at the same
augmented state \(z_t\). By~\eqref{eq:control_law}, both
yield the same \(u_t\) and \(x_{t+1}\), but
\begin{equation}
    u_{t+1}^{a}-u_{t+1}^{b}
    =E_0\Gamma(W_a-W_b)\Uhat_t.
    \label{eq:delay}
\end{equation}
Thus \(W\) can first affect the input at \(t+1\). 
\end{remark}

\section{Stabilisation via Warm-Start Design}
\label{sec:design}
With \(N,\Sigma,\lambda\) fixed, our objective is to find
a constant gain \(W\) that makes \(\A(W)\) Schur stable.
We first identify which signals are available for feedback
and which limitations persist for every choice of \(W\).
We then derive a sufficient LMI for gain synthesis and
specialise it to two one-parameter families.

\subsection{Static Output-Feedback Formulation}
\begin{figure}[!t]
    \centering
    \includegraphics[width=\columnwidth]{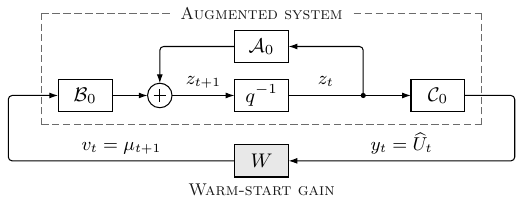}
    \caption{Static output-feedback representation of MPPI.
    The warm-start gain \(W\) maps the updated control plan
    \(y_t=\Uhat_t\) to the next sampling mean
    \(v_t=\mu_{t+1}\). The block \(q^{-1}\) denotes a unit delay.}
    \label{fig:mppi_sof}
\end{figure}

As illustrated in Fig.~\ref{fig:mppi_sof}, we take the
updated control plan \(\Uhat_t\) as the output \(y_t\)
of the augmented system and the next sampling mean
\(\mu_{t+1}\) as its input \(v_t\).
Define
\begin{equation}
\begin{aligned}
    \Aq&=\bmat{A-G\Lambda&G\Gamma\\0&0},
    &\Bq&=\bmat{0\\I_d},\\
    \Cq&=\begin{bmatrix}-\Lambda&\Gamma\end{bmatrix}.
\end{aligned}
\label{eq:blocks}
\end{equation}
Equations~\eqref{eq:update} and~\eqref{eq:acl} now give
\begin{equation}
    z_{t+1}=\Aq z_t+\Bq v_t,\quad
    y_t=\Cq z_t,\quad v_t=Wy_t.
    \label{eq:sof}
\end{equation}
Thus, \(\A(W)=\Aq+\Bq W\Cq\). The closed-loop origin is globally exponentially
stable if and only if \(\rho(\A(W))<1\).

\begin{lemma}\label{lem:necessary}
If \(\rho(\A(W))<1\) for some \(W\), then \((A,B)\) is
stabilisable and \((F,A)\) is detectable.
\end{lemma}
The proof is given in Appendix~\ref{app:necessary}.

\begin{remark}\normalfont\label{rem:necessary}
The first condition concerns the plant. Every mode on or
outside the unit circle must be controllable. The second
concerns the cost and horizon. The state enters the relative
cost of two plans through \(Fx_t\) in~\eqref{eq:cond}.
An unstable mode invisible to \(F\) is therefore also
invisible to the weighted update. If \(Av=\zeta v\),
\(|\zeta|\ge1\) and \(Fv=0\) for some \(v\ne0\), then
\(\Lambda v=0\) by~\eqref{eq:update}. Starting from \(x_0=v\) and \(\mu_0=0\), the nominal
update gives \(\Uhat_0=0\). Hence \(\mu_1=0\) and
\(x_1=\zeta v\). Induction gives \(\Uhat_t=0\) for all
\(t\), independently of \(W\). For a complex eigenvector
take real and imaginary parts of the resulting trajectory.
Thus the horizon or cost can preclude stabilisation by
warm starts even for a stabilisable plant.
\end{remark}

The next limitation concerns the strength of the explicit
state feedback. It extends the fixed-shift result
in~\cite[Th.~2]{ito} to gains that may be redesigned as
the sampling covariance changes.

\begin{lemma}\label{lem:uniform}
Suppose \(\rho(A)>1\). Fix \(\lambda>0\) and
\(\Sigma_0\succ0\), and set \(\Sigma=\eta\Sigma_0\).
For every finite gain bound \(\kappa\ge0\), there exists
\(\eta_\kappa>0\) such that \(\rho(\A(W))>1\) whenever
\(0<\eta<\eta_\kappa\) and \(\|W\|_2\le\kappa\).
\end{lemma}
The proof is given in Appendix~\ref{app:uniform}.

\begin{remark}\normalfont\label{rem:limitation}
As \(\eta\to0\), \(\Lambda\to0\) and \(\Gamma\to I_d\).
The updated plan approaches the sampling mean and loses
sensitivity to the measured state. Lemma~\ref{lem:uniform}
shows that no uniformly bounded family of gains can offset
this loss when \(\rho(A)>1\), even if a different gain is
chosen for each \(\eta\).
\end{remark}

\subsection{A Sufficient LMI for Gain Synthesis}

 For \(D=\A(W)\)
and a prescribed \(0<\gamma\le1\), the discrete-time
Lyapunov theorem gives the exact test
\begin{equation}
 \rho(D)<\gamma
 \quad\Longleftrightarrow\quad
 \exists P\succ0:\ D\trp PD\prec\gamma^2P .
 \label{eq:lyap}
\end{equation}
When both \(P\) and \(W\) are unknown, however,
the Schur complement form of~\eqref{eq:lyap} involves
the bilinear term \(P\Bq W\), making the synthesis
problem nonconvex.

A natural approach is to consider a block-diagonal
Lyapunov matrix
\[
    P=\diag(X,Q_\mu), ~X\in\RR^{n\times n},~ Q_\mu\in\RR^{d\times d}
\]
which assigns separate quadratic terms to the plant
state and the sampling mean. Owing to the structure
of \(\Bq\), this choice gives
\[
    P\Bq W=
    \begin{bmatrix}
        0\\Q_\mu W
    \end{bmatrix},
\]
allowing the bilinear term to be eliminated through
the substitution \(Y=Q_\mu W\).

This choice cannot certify a warm start that restores
stability when the cold start is unstable.
Indeed, for \(z=\col(x,0)\), \eqref{eq:lyap} requires
\[
 (A-G\Lambda)\trp X(A-G\Lambda)
 +\Lambda\trp W\trp Q_\mu W\Lambda\prec\gamma^2X .
\]
The second term is positive semidefinite. Consequently, the
cold-start matrix must already satisfy
\(\rho(A-G\Lambda)<\gamma\). To retain the coupling
between \(x\) and \(\mu\), we adapt the output-feedback
construction in~\cite{rubio}.

\begin{theorem}\label{thm:lmi}
Fix \(T\in\RR^{d\times n}\) and \(0<\gamma\le1\).
For \(X\succ0\), \(Q_\mu\succ0\) and \(Y\in\RR^{d\times d}\), let
\begin{equation}
\begin{aligned}
 P&=\bmat{X+T\trp Q_\mu T&T\trp Q_\mu\\ Q_\mu T&Q_\mu},~ L=P\Aq+\bmat{T\trp\\I_d}Y\Cq .
\end{aligned}\label{eq:cert}
\end{equation}
If \(X,Q_\mu,Y\) satisfy the LMI
\begin{equation}
 \bmat{\gamma^2P&L\trp\\L&P}\succ0,
 \label{eq:lmi}
\end{equation}
then \(W=Q_\mu^{-1}Y\) gives \(\rho(\A(W))<\gamma\).
\end{theorem}
The proof is given in Appendix~\ref{app:lmi}.

\begin{remark}\label{rem:coupling}
\normalfont
The matrix \(T\) in~\eqref{eq:cert} determines the coupling
between the plant state and the sampling mean in the
Lyapunov function. For \(z=\col(x,\mu)\), we have
\begin{equation}
    z\trp Pz=x\trp Xx+e\trp Q_\mu e,
    \qquad e=\mu+Tx.
    \label{eq:lyapunov_decomposition}
\end{equation}
In particular, \(T=0\) recovers the block-diagonal
Lyapunov matrix, while \(T=\LL\) yields
\(e=\mu-U^\star(x)\), the deviation of the sampling
mean from the optimal control plan.

Any \(P\succ0\), partitioned conformably with \(z\),
admits the parametrisation in~\eqref{eq:cert} with
\[
    Q_\mu=P_{22},\quad T=P_{22}^{-1}P_{21},\quad
    X=P_{11}-P_{12}T.
\]
Fixing \(T\) makes~\eqref{eq:lmi} convex for a given
\(\gamma\) but restricts the admissible certificates.
Infeasibility for one \(T\) therefore does not rule out
stabilisation. For fixed \(T\), feasibility is preserved as
\(\gamma\) increases, so bisection approximates the infimum
of the feasible values of \(\gamma\).
\end{remark}

\subsection{Structured Warm-Start Design}
\label{sec:structured}

A general \(W\) has \(d^2\) entries. To see how much can
be achieved with just one scalar gain, consider two
families for \(N\ge2\). Both start from the same
zero-padded shift. They differ in which inputs they scale.

\subsubsection{Scaled Shift}
We extend the attenuated shift in Table~\ref{tab:warm_start}
to \(0\le\alpha\le1\) by setting
\begin{equation}
 W_{\mathrm{s}}(\alpha)=
 \bmat{0_{m(N-1)\times m}&\alpha I_{m(N-1)}\\
       0_{m\times m}&0_{m\times m(N-1)}} .
 \label{eq:attenuated}
\end{equation}
This scales all retained inputs and appends zero,
\[
 W_{\mathrm{s}}(\alpha)\Uhat_t
 =\col(\alpha\hat u_{1|t},\ldots,\alpha\hat u_{N-1|t},0).
\]
The endpoints \(\alpha=0\) and \(\alpha=1\) recover
\emph{cold start} and \emph{shift and zero-pad}, respectively.

\subsubsection{Tail Scaling}
We propose to keep every unused input unchanged and
scale only the copy appended at the end. For
\(0\le\beta\le1\), define
\begin{equation}
 W_{\mathrm{t}}(\beta)=
 \bmat{0_{m(N-1)\times m}&I_{m(N-1)}\\
       0_{m\times m}&\beta\bar E} ,
 \label{eq:tail}
\end{equation}
where \(\bar E=[\,0_{m\times m(N-2)}\ \ I_m\,]\)
selects the last retained input (\(\bar E=I_m\) for \(N=2\)).
The next mean is
\[
 W_{\mathrm{t}}(\beta)\Uhat_t
 =\col(\hat u_{1|t},\ldots,\hat u_{N-1|t},\beta\hat u_{N-1|t}).
\]
The endpoints \(\beta=0\) and \(\beta=1\) recover
\emph{shift and zero-pad} and \emph{shift and repeat}, respectively.

The last block of the mean can affect the very next input.
For two tail gains \(\beta_a,\beta_b\) at a common \(z_t\),
Remark~\ref{rem:delay} gives
\begin{equation}
 u_{t+1}^{a}-u_{t+1}^{b}
 =(\beta_a-\beta_b)E_0\Gamma E_{N-1}\trp\hat u_{N-1|t}.
 \label{eq:tail_effect}
\end{equation}
The block \(E_0\Gamma E_{N-1}\trp\) couples the last mean
block to the first control input. Distinct gains change
the next input precisely when this block maps the final
planned input to a nonzero vector.

\subsubsection{LMI-Based Synthesis}
Both families are affine in their scalar gains. Recall that the change of
variables \(Y=Q_\mu W\) introduces products between
\(Q_\mu\) and the scalar gain. To preserve convexity,
we fix \(Q_\mu\succ0\) and impose one of the following
affine constraints:
\begin{equation}
\begin{aligned}
    Y&=Q_\mu W_{\mathrm{s}}(\alpha),
    &0\leq\alpha\leq1,\\
  \text{or, }  Y&=Q_\mu W_{\mathrm{t}}(\beta),
    &0\leq\beta\leq1.
\end{aligned}
\label{eq:tail_lmi}
\end{equation}
For fixed \(T,Q_\mu,\gamma\), the LMI is affine in \(X\)
and the selected scalar gain. The certified gains form a
possibly empty interval by convexity. When nonempty, its
endpoints are the infimum and supremum of that scalar
subject to~\eqref{eq:lmi} and the selected constraint
in~\eqref{eq:tail_lmi}.

In practice, one can first test a structured family and
check the recovered gain directly using~\eqref{eq:acl}.
If no gain in that family stabilises the loop, the full
matrix \(W\) may still stabilise it. To search for such a
gain, leave \(Y\) free in Theorem~\ref{thm:lmi}. Section~\ref{sec:pend} illustrates
this distinction.

\section{Finite-Sample Analysis and Probabilistic Guarantees}
\label{sec:finite}

With \(K\) samples per step, the warm start feeds plan
errors back into the controller. We relate the error
that the closed loop can tolerate to the probability
of an exit over a finite horizon.

\subsection{Nominal Contraction and Sampling Error}

At the augmented state \(z_t\) reached by the sampled
controller, define the plan error
\begin{equation}
    \varepsilon_t=\Uhat_t^{(K)}-\Uhat_t,\qquad
    \Uhat_t=-\Lambda x_t+\Gamma\mu_t .
    \label{eq:sampling_error}
\end{equation}
Both plans are evaluated at the same \(z_t\).
Substituting~\eqref{eq:sampling_error} into
\eqref{eq:plant} and~\eqref{eq:warm_start} gives
\begin{equation}
    z_{t+1}=\A(W)z_t+\mathcal D(W)\varepsilon_t,\quad
    \mathcal D(W)=\bmat{G\\W}.
    \label{eq:noise}
\end{equation}
The plant receives \(G\varepsilon_t\), while the warm
start passes \(W\varepsilon_t\) to the next sampling mean.

Let \(P\succ0\) satisfy~\eqref{eq:lyap} for \(D=\A(W)\)
and \(0<\gamma<1\). In the norm
\(\|z\|_P=(z\trp Pz)^{1/2}\), we have
\begin{equation}
    \|\A(W)z\|_P\leq\gamma\|z\|_P,\qquad
    c_W=\|P^{1/2}\mathcal D(W)\|_2 .
    \label{eq:error_gain}
\end{equation}
Here \(\gamma\) bounds the nominal contraction factor
and \(c_W\) measures the worst-case amplification of the
plan error. By~\eqref{eq:noise},
\begin{equation}
    \|z_{t+1}\|_P
    \leq \gamma\|z_t\|_P+c_W\|\varepsilon_t\|_2 .
    \label{eq:one_step_error}
\end{equation}

For \(b>0\) and \(c_W>0\), define
\begin{equation}
    \mathcal B_b=\{z:\|z\|_P\leq b\},\qquad
    \delta_b=\frac{(1-\gamma)b}{c_W}.
    \label{eq:safe_ball}
\end{equation}
If \(z_t\in\mathcal B_b\), the nominal step leaves a
margin of at least \((1-\gamma)b\) to the boundary.
Hence \(\|\varepsilon_t\|_2\leq\delta_b\) guarantees
\(z_{t+1}\in\mathcal B_b\). A smaller \(\gamma\) increases
this margin, but a larger \(c_W\) can offset that benefit.

\subsection{Exit Probability and Sampling Budget}

A first exit requires a plan error exceeding \(\delta_b\)
while \(z_t\) is still in \(\mathcal B_b\).
To bound the probability of such an error, we use
self-normalised importance sampling
techniques~\cite{agapiou2017importance,lei}.

Let \(\mathcal H_t\) denote the history up to \(z_t\),
before sampling at step \(t\). Conditional on
\(\mathcal H_t\), assume that the \(K\) plans are
independent draws from \(p_t=\N(\mu_t,\Sigma)\).
For \(z_t=z\) and \(\pi_t\) in~\eqref{eq:target}, let
\begin{equation}
    a(U)=\frac{\pi_t(U)}{p_t(U)},\qquad
    \xi(U)=a(U)(U-\Uhat_t).
    \label{eq:importance_ratio}
\end{equation}
The plan error is the sample mean of \(\xi\) divided
by that of \(a\). Since \(\E_{p_t}[\xi]=0\) and
\(\E_{p_t}[a]=1\), we measure their fluctuations
at error threshold \(\delta>0\) by
\begin{equation}
    h_\delta(z)=\E_{p_t}\!\left[
    (a(U)-1)^2+\frac{\|\xi(U)\|_2^2}{\delta^2}\right].
    \label{eq:h_delta}
\end{equation}

\begin{theorem}\label{thm:finite}
Suppose the conditional sampling assumption holds
and \(P\succ0\) satisfies~\eqref{eq:lyap} for \(D=\A(W)\)
and \(0<\gamma<1\). Let \(b>0\), \(c_W>0\) and
\(z_0\in\mathcal B_b\). Then
\(\bar h_b=\sup_{z\in\mathcal B_b}h_{\delta_b}(z)<\infty\).
For any integer \(H_s\geq1\), the probability of an exit
within \(H_s\) steps satisfies
\begin{equation}
    \Pr\!\left(\max_{0\leq t\leq H_s}\|z_t\|_P>b\right)
    \leq\frac{2H_s\bar h_b}{K}.
    \label{eq:exit}
\end{equation}
For any \(\epsilon\in(0,1)\), the sampling budget
\begin{equation}
    K\geq\left\lceil\frac{2H_s\bar h_b}{\epsilon}\right\rceil
    \label{eq:sample_complexity}
\end{equation}
therefore guarantees
\begin{equation}
    \Pr\!\left(z_t\in\mathcal B_b\ \text{for all }0\leq t\leq H_s\right)
    \geq1-\epsilon .
    \label{eq:prob_guarantee}
\end{equation}
\end{theorem}
The proof is given in Appendix~\ref{app:finite}.

\begin{remark}\normalfont\label{rem:sample_budget}
Theorem~\ref{thm:finite} relies on a conditional
second-moment analysis of self-normalised importance
sampling and a uniform worst-case bound over
\(\mathcal B_b\).
Consequently, the resulting probability bound can be
conservative, particularly over long horizons.
Moreover, a sampling error exceeding \(\delta_b\)
does not necessarily lead to an exit.

For fixed \(H_s\), the bound in~\eqref{eq:exit}
decays as \(\mathcal O(1/K)\).
More importantly, it reveals two competing effects
of warm-start design.
A smaller \(\gamma\) gives a tighter bound on
nominal contraction, while \(c_W\) quantifies
the worst-case amplification of plan errors.
For a common Lyapunov matrix \(P\) and fixed \(b\),
the ratio  $(1-\gamma)/c_W$
determines the admissible sampling error in
\eqref{eq:safe_ball}.
With all other MPPI parameters fixed, increasing
this ratio cannot increase the probability bound
in~\eqref{eq:exit}, although the actual exit
probability need not follow the same ordering.
\end{remark}

\begin{remark}\normalfont\label{rem:finite_stability}
For finite \(K\) and \(B\neq0\), no warm-start
gain \(W\) can render the origin mean-square
exponentially stable under the sampling scheme
considered here. Indeed, \(\mathcal D(W)\neq0\)
for every \(W\). At \(z_t=0\), all \(K\) Gaussian
samples lie in an open ball disjoint from
\(\ker\mathcal D(W)\) with positive probability.
By convexity, their weighted mean also lies in
this ball, yielding \(z_{t+1}\neq0\).
Thus, the origin is not invariant, which motivates
the finite-horizon probabilistic guarantees in
Theorem~\ref{thm:finite}.
\end{remark}

\section{Numerical Results}
\label{sec:ex}

We first test how tail scaling affects nominal stability
and exit risk. We then design a full gain where both
structured families fail. Both examples use \(\lambda=1\)
and the stabilising Riccati solution for \(P_N\).
Only \(W\) varies across initialisations.

\subsection{Tail Scaling for a Scalar Plant}
\label{sec:scalar}

Consider \(x_{t+1}=1.5x_t+u_t\) with \(x_0=1\), \(\mu_0=0\),
\(N=2\), \(Q=1/4\), \(R=1/2\), \(P_N=1\) and \(\Sigma=I_2/18\).
By~\eqref{eq:update},
\[
 \Lambda=\frac{1}{110}\bmat{32\\19},\qquad
 \Gamma=\frac{1}{110}\bmat{84&-12\\-12&96}.
\]

\subsubsection{Stability Analysis}
All five conventional rules are unstable (Table~\ref{tab:poles}).
For \emph{Scaled~Shift}~\eqref{eq:attenuated}, we have
\(\rho(\A(W_{\mathrm{s}}(\alpha)))={(133-12\alpha)/110}\geq1.1\)
for all \(\alpha\in[0,1]\).
For our proposed \emph{Tail~Scaling} strategy~\eqref{eq:tail},
let \(D_\beta=\A(W_{\mathrm{t}}(\beta))\). Then
\begin{equation}
 \det(\zeta I_3-D_\beta)
 =\zeta\left(\zeta^2-\frac{121+96\beta}{110}\zeta
                     +\frac{57\beta}{55}\right).
 \label{eq:scalar_poly}
\end{equation}
The resulting stability interval is approximately
\begin{equation}
    0.6111 < \beta < 0.9649.
    \label{eq:beta_interval}
\end{equation}
Neither \(\beta=0\) nor \(\beta=1\) stabilises the loop.
At \(\beta=0.75\), we obtain \(\rho(D_\beta)\approx0.8816\)
with the certificate
\[
 P=\bmat{3&2&5\\2&3&1\\5&1&13}\succ0,\qquad
 D_\beta\trp P D_\beta\prec0.9^2P.
\]
\begin{table}[!b]
\caption{Scalar Plant Under Six Initialisation Rules}
\label{tab:poles}
\centering\footnotesize
\renewcommand{\arraystretch}{1.06}
\setlength{\tabcolsep}{1.5pt}
\begin{tabular*}{\columnwidth}{@{\extracolsep{\fill}}lrrr@{}}
\toprule
 & \(K\to\infty\) & \multicolumn{2}{c}{\(K=1024\)}\\
\cmidrule(lr){2-2}\cmidrule(l){3-4}
Initialisation & \(\rho(\A(W))\) & Ball exits & \(|x_t|\geq10\)\\
\midrule
Cold start                    &1.2091&500&500\\
Direct reuse                  &1.0248&500&490\\
Shift and zero-pad            &1.1000&500&500\\
Attenuated shift (\(\alpha=0.5\)) &1.1545&500&500\\
Shift and repeat              &1.0180&500&407\\
\midrule
Tail scaling (\(\beta=0.75\)) &\textbf{0.8816}&\textbf{1}&\textbf{0}\\
\bottomrule
\end{tabular*}
\par\smallskip
\parbox{\columnwidth}{Counts are out of 500 trials per rule over 60 control steps.}
\end{table}

\begin{table}[!b]
\caption{Scalar Exit Counts in 500 Trials With \(\beta=0.75\)}
\label{tab:budget}
\centering\footnotesize
\renewcommand{\arraystretch}{1.08}
\setlength{\tabcolsep}{1pt}
\begin{tabular*}{\columnwidth}{@{\extracolsep{\fill}}lrrrrrrrr@{}}
\toprule
\(K\) &32&64&128&256&512&1024&2048&4096\\
\midrule
Ball exits &345&223&113&36&5&1&0&0\\
\(|x_t|\geq10\) &244&89&8&0&0&0&0&0\\
\bottomrule
\end{tabular*}
\end{table}

\subsubsection{Sampling Budget and Exit Probability}
\label{sec:mc}

We next investigate how the sampling budget and
warm-start gain affect finite-sample performance.
For a fair comparison, we use the same monitoring
set \(\mathcal B_b\), with the preceding matrix \(P\),
\(b=\|z_0\|_P=\sqrt{3}\) and \(H_s=60\).
Although \(P\) certifies nominal contraction at
\(\beta=0.75\), it need not do so for other gains.
We conduct 500 independent trials per setting,
using common Gaussian perturbations across gains
and nested samples across budgets.
We separately record exits from \(\mathcal B_b\)
and large state excursions defined by
\(|x_t|\geq10\).

As shown in Table~\ref{tab:poles}, at \(K=1024\),
all five conventional initialisations lead to exits
in every trial, whereas tail scaling with
\(\beta=0.75\) yields only one exit and no large
state excursions.
Table~\ref{tab:budget} further illustrates the effect
of the sampling budget. For \(\beta=0.75\), the
empirical exit probability decreases from \(44.6\%\)
at \(K=64\) to \(0.2\%\) at \(K=1024\), with no
exits observed at \(K=2048\) or \(4096\).
This trend is consistent with the \(\mathcal O(1/K)\)
upper bound established in Theorem~\ref{thm:finite}
for fixed \(H_s\).

\begin{figure}[!t]
    \centering
    \includegraphics[width=\columnwidth]
    {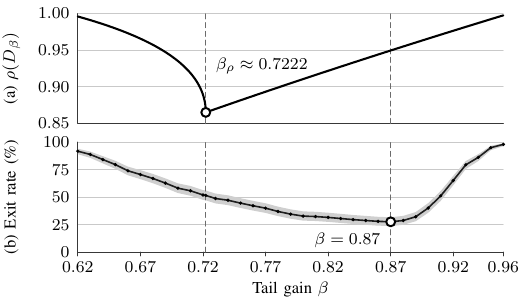}
    \caption{Effect of the tail gain \(\beta\) on
    (a) the nominal spectral radius and
    (b) the empirical exit probability over 60 control
    steps at \(K=64\). Shading indicates pointwise
    95\% Clopper--Pearson confidence intervals from
    500 trials per gain. Open circles mark the
    respective minima among the tested gains.}
    \label{fig:gain_tradeoff}
\end{figure}

\emph{Does minimising the nominal spectral radius
also minimise the exit probability?}
The nominal spectral radius \(\rho(D_\beta)\)
attains its minimum at \(\beta_\rho\approx0.7222\),
where the discriminant of the quadratic factor
in~\eqref{eq:scalar_poly} vanishes.
Fig.~\ref{fig:gain_tradeoff} compares \(\beta_\rho\)
with 35 equally spaced gains in \([0.62,0.96]\).
At \(K=64\), the empirical exit probability is
\(51.6\%\) at \(\beta_\rho\) and reaches its lowest
observed value of \(27.6\%\) at \(\beta=0.87\).
Thus, the nominal spectral radius and the empirical
exit probability need not be minimised by the same
warm-start gain.

\subsection{General Gain Design for a Two-State System}
\label{sec:pend}

The preceding example shows that scaling only the
appended control input can stabilise MPPI.
We now investigate whether a general warm-start
matrix can achieve stabilisation when both structured
strategies fail.

Consider the discrete-time system
\[
    x_{t+1}=
    \begin{bmatrix}
        1 & 0.2\\
        0.2 & 1
    \end{bmatrix}x_t+
    \begin{bmatrix}
        0\\0.2
    \end{bmatrix}u_t,
\]
with \(N=4\), \(Q=I_2\), \(R=0.1\) and
\(\Sigma=I_4/40\).

As shown in Table~\ref{tab:pendulum}, all five
conventional initialisations yield unstable
closed-loop dynamics.
Furthermore, numerical minimisation over
\(\alpha,\beta\in[0,1]\) gives minimum spectral
radii of \(1.1283\) and \(1.0483\) for
\emph{Scaled Shift} and \emph{Tail Scaling},
respectively, indicating that neither structured
family can stabilise this system.

We therefore remove the structural constraints
on \(W\) and apply Theorem~\ref{thm:lmi}.
Following Remark~\ref{rem:coupling}, we choose
\(T=\LL\) so that \(e=\mu-U^\star(x)\).
For \(\gamma=0.9\), solving the LMI
in~\eqref{eq:lmi} yields the warm-start gain
\[
\setlength{\arraycolsep}{3pt}
W=\begin{bmatrix}
-10.73167 & 17.76370 & 12.18652 & -11.08602\\
 -5.78213 &  9.52274 &  6.58606 &  -5.82102\\
 -3.19068 &  5.21717 &  3.64999 &  -3.09337\\
 -1.81952 &  2.94643 &  2.09341 &  -1.67342
\end{bmatrix}.
\]
Direct substitution into~\eqref{eq:acl} gives
\[
    \rho(\A(W))\approx0.8592<\gamma,
\]
confirming exponential stability of the nominal
closed loop. Using the proposed LMI, we design \(W\) as the gain
on the hidden feedback path and thereby stabilise the
nominal closed loop even when both structured strategies
fail.

\begin{table}[!t]
\caption{Closed-Loop Spectral Radii for the Two-State System}
\label{tab:pendulum}
\centering
\footnotesize
\renewcommand{\arraystretch}{1.12}
\setlength{\tabcolsep}{2pt}
\begin{tabular*}{\columnwidth}
{@{\extracolsep{\fill}}llr@{}}
\toprule
Initialisation & Parameter & \(\rho(\A(W))\)\\
\midrule
Cold start
    & --- & 1.1680\\
Direct reuse
    & --- & 1.0614\\
Shift and zero-pad
    & \(\alpha=1\) & 1.1283\\
Attenuated shift
    & \(\alpha=0.5\) & 1.1540\\
Shift and repeat
    & \(\beta=1\) & 1.0589\\
\midrule
Best scaled shift
    & \(\alpha=1\) & 1.1283\\
Best tail scaling
    & \(\beta\approx0.98023\) & 1.0483\\
General LMI gain
    & \(\gamma=0.9\) & \textbf{0.8592}\\
\bottomrule
\end{tabular*}
\end{table}

\section{Conclusion}

We have shown that the warm start in MPPI closes a
hidden feedback path from the updated control plan
to the next sampling mean. For unconstrained linear
quadratic problems, we have formulated warm-start
design as a static output-feedback stabilisation
problem and derived an LMI for synthesising
stabilising gains. Our numerical examples have
demonstrated that changing the warm start alone
can stabilise the nominal closed loop while keeping
the prediction horizon, sampling covariance and
temperature fixed.

We have also established a finite-horizon
probabilistic guarantee for MPPI under a finite
sampling budget. Our analysis and numerical results
highlight the dual role of the warm-start gain in
shaping nominal closed-loop stability and the
propagation of sampling errors.

We believe that the hidden feedback path identified
in this paper opens the door to a much broader class
of warm-start designs for MPPI. In particular, one
may consider general causal warm-start policies
of the form
\[
\begin{aligned}
    s_{t+1}   &= g(t,s_t,x_t,\Uhat_t^{(K)}),\\
    \mu_{t+1} &= f(t,s_t,x_t,\Uhat_t^{(K)}),
\end{aligned}
\]
where \(g\) updates the internal state \(s_t\) and
\(f\) determines the next sampling mean.
Such policies may be static or dynamic, linear or
nonlinear, and time-invariant or time-varying.
The warm-start rule \(\mu_{t+1}=W\Uhat_t^{(K)}\)
studied in this paper is a static, linear,
time-invariant special case.

A particularly promising direction is to exploit
this additional design freedom to balance nominal
contraction against sampling error amplification,
with the aim of reducing the finite-horizon exit
probability for a given sampling budget while
preserving nominal closed-loop stability.

\appendices

\section{Proof of Lemma~\ref{lem:necessary}}
\label{app:necessary}

\begin{IEEEproof}
We use the Popov--Belevitch--Hautus test.
If \((A,B)\) is not stabilisable, there exist
\(\zeta\in\mathbb C\), \(|\zeta|\ge1\), and
\(w\in\mathbb C^n\setminus\{0\}\) with
\(w^*A=\zeta w^*\) and \(w^*B=0\), where \((\cdot)^*\) denotes
conjugate transpose. Since \(w^*G=w^*BE_0=0\),
\begin{align*}
 \begin{bmatrix}w^*&0\end{bmatrix}\A(W)
 &=\begin{bmatrix}w^*(A-G\Lambda)&w^*G\Gamma\end{bmatrix}\\
 &=\zeta\begin{bmatrix}w^*&0\end{bmatrix}.
\end{align*}
If \((F,A)\) is not detectable, there are
\(\zeta\in\mathbb C\), \(|\zeta|\ge1\), and
\(v\in\mathbb C^n\setminus\{0\}\) with
\(Av=\zeta v\) and \(Fv=0\). By~\eqref{eq:update},
\(\Lambda v=(2/\lambda)M^{-1}Fv=0\). Hence
\[
 \A(W)\bmat{v\\0}
 =\bmat{(A-G\Lambda)v\\-W\Lambda v}
 =\zeta\bmat{v\\0}.
\]
Either failure leaves an eigenvalue of modulus at least
one for every \(W\).
\end{IEEEproof}

\section{Proof of Lemma~\ref{lem:uniform}}
\label{app:uniform}

\begin{IEEEproof}
Suppose the claim fails for some finite \(\kappa\ge0\).
There must then be a sequence \(\eta_j>0\) converging to
zero and gains \(W_j\) such that
\[
 \|W_j\|_2\le\kappa,\qquad \rho(D_j)\le1,
\]
where \(D_j\) denotes~\eqref{eq:acl} with \(W=W_j\)
and \(\Sigma=\eta_j\Sigma_0\). The bounded gains have
a convergent subsequence. Relabel it so that
\(W_j\to W_\infty\). Denote the corresponding matrices
in~\eqref{eq:update} by \(\Gamma_j,\Lambda_j\). Then
\begin{align*}
 \Gamma_j&=(I_d+(2\eta_j/\lambda)\Sigma_0H)^{-1}\to I_d,\\
 \Lambda_j&=(I_d-\Gamma_j)\LL\to0.
\end{align*}
Consequently,
\[
 D_j=\bmat{A-G\Lambda_j&G\Gamma_j\\-W_j\Lambda_j&W_j\Gamma_j}
 \ \longrightarrow\ \bmat{A&G\\0&W_\infty}.
\]
Continuity of the spectral radius and the block triangular
form of the limit give
\[
 \lim_{j\to\infty}\rho(D_j)=
 \max\{\rho(A),\rho(W_\infty)\}\ge\rho(A)>1.
\]
This contradicts \(\rho(D_j)\le1\) for every \(j\).
\end{IEEEproof}

\section{Proof of Theorem~\ref{thm:lmi}}
\label{app:lmi}

\begin{IEEEproof}
The change of coordinates \((x,\mu)\mapsto(x,e)\)
in~\eqref{eq:lyapunov_decomposition} is invertible.
Thus \(X\succ0\) and \(Q_\mu\succ0\) imply \(P\succ0\).
By~\eqref{eq:blocks} and~\eqref{eq:cert},
\[
 P\Bq=\bmat{T\trp\\I_d}Q_\mu .
\]
Substituting \(Y=Q_\mu W\) into~\eqref{eq:cert} gives
\begin{align*}
 L &=P\Aq+P\Bq W\Cq=P\A(W).
\end{align*}
The Schur complement of the lower-right block
in~\eqref{eq:lmi} is therefore
\[
 \gamma^2P-L\trp P^{-1}L
 =\gamma^2P-\A(W)\trp P\A(W)\succ0.
\]
By~\eqref{eq:lyap}, \(\rho(\A(W))<\gamma\).
\end{IEEEproof}

\section{Proof of Theorem~\ref{thm:finite}}
\label{app:finite}

\begin{IEEEproof}
Write \(\E_t[\cdot]=\E[\cdot\mid\mathcal H_t]\) and
\(\Pr_t(\cdot)=\Pr(\cdot\mid\mathcal H_t)\), conditioning
on the history before the current draw. Given \(\mathcal H_t\),
the plans \(U_i=U_t^{(i)}\), \(i=1,\ldots,K\), are independent
with density \(p_t\).

\emph{Step 1. Conditional sampling error.}
Let \(a_i=a(U_i)\) and \(\xi_i=\xi(U_i)\), and denote their
sample means by \(\bar a\) and \(\bar\xi\). Since
\(a(U)p_t(U)=\pi_t(U)\), \eqref{eq:target} gives
\begin{align*}
 \E_t[a_i]&=\int_{\RR^d}\pi_t(U)\,\mathrm dU=1,\\
 \E_t[\xi_i]&=\int_{\RR^d}(U-\Uhat_t)\pi_t(U)\,\mathrm dU=0.
\end{align*}
The normalised weights are \(w_i=a_i/\sum_{j=1}^K a_j\).
Using~\eqref{eq:sample} and~\eqref{eq:sampling_error},
\[
 \varepsilon_t
 =\frac{\sum_{i=1}^K a_i(U_i-\Uhat_t)}{\sum_{i=1}^K a_i}
 =\frac{\bar\xi}{\bar a}.
\]
The denominator is random and may depend on \(\bar\xi\).
Thus \(\E_t[\bar\xi]=0\) does not imply zero conditional
mean for the ratio. We control the two fluctuations separately.
For distinct \(i,j\), conditional independence yields
\[
 \E_t[(a_i-1)(a_j-1)]=0,\qquad \E_t[\xi_i\trp\xi_j]=0.
\]
Only diagonal terms remain in the second moments,
\begin{align*}
 \E_t[(\bar a-1)^2]
 &=\frac{1}{K^2}\sum_{i=1}^K\E_t[(a_i-1)^2]
 =\frac{\E_{p_t}[(a-1)^2]}{K},\\
 \E_t[\|\bar\xi\|_2^2]
 &=\frac{1}{K^2}\sum_{i=1}^K\E_t[\|\xi_i\|_2^2]
 =\frac{\E_{p_t}[\|\xi\|_2^2]}{K}.
\end{align*}
For \(\delta>0\), the event \(\|\varepsilon_t\|_2\ge\delta\)
implies \(0<\bar a\le\|\bar\xi\|_2/\delta\). On this event,
\begin{align*}
 1&=((1-\bar a)+\bar a)^2\le2((1-\bar a)^2+\bar a^2)\\
  &\le2\left((1-\bar a)^2+\|\bar\xi\|_2^2/\delta^2\right).
\end{align*}
Applying Markov's inequality conditionally on
\(\mathcal H_t\) and using~\eqref{eq:h_delta} gives
\begin{equation}
 \Pr\nolimits_t(\|\varepsilon_t\|_2\ge\delta)
 \le2\E_t\!\left[(1-\bar a)^2+
      \frac{\|\bar\xi\|_2^2}{\delta^2}\right]
 =\frac{2h_\delta(z_t)}{K}.
 \label{eq:budget}
\end{equation}

\balance
\emph{Step 2. Uniform bound on \(\mathcal B_b\).}
Fix \(z_t=\col(x,\mu)\) and write \(U=\mu+v\),
where \(v\sim\N(0,\Sigma)\). The normalising constant
in~\eqref{eq:target} is \(Z(z_t)=Z_t=\E_v[e^{-J(x,\mu+v)/\lambda}]\).
The integrand is continuous in \(z_t\) and bounded by one
since \(J\ge0\). Dominated convergence therefore gives
continuity of \(Z\). As \(Z>0\) on the compact ball,
\(\underline Z=\min_{z\in\mathcal B_b}Z(z)>0\).
Hence \(a(U)=e^{-J(x,U)/\lambda}/Z(z_t)\le1/\underline Z\)
and~\eqref{eq:importance_ratio} gives
\begin{align*}
 \E_{p_t}[\|\xi(U)\|_2^2]
 &\le\frac{\E_{p_t}[\|U-\Uhat_t\|_2^2]}{\underline Z^2}=\frac{\operatorname{tr}(\Sigma)+\|\mu-\Uhat_t\|_2^2}
          {\underline Z^2}.
\end{align*}
Both \(\mu\) and \(\Uhat_t=-\Lambda x+\Gamma\mu\)
are bounded on \(\mathcal B_b\). Thus the two moments
in~\eqref{eq:h_delta} are uniformly bounded for
\(\delta=\delta_b>0\), which proves \(\bar h_b<\infty\).

\emph{Step 3. First exit from \(\mathcal B_b\).}
If \(z_t\in\mathcal B_b\) and \(\|\varepsilon_t\|_2\le\delta_b\),
then~\eqref{eq:one_step_error} and~\eqref{eq:safe_ball} give
\[
 \|z_{t+1}\|_P\le\gamma b+c_W\delta_b
 =\gamma b+(1-\gamma)b=b.
\]
Let \(\tau_b=\inf\{t\ge0:\|z_t\|_P>b\}\), with
\(\inf\varnothing=\infty\). An exit at \(t+1\) for the
first time requires \(\tau_b>t\) and
\(\|\varepsilon_t\|_2>\delta_b\). The survival event
\(\{\tau_b>t\}\) is \(\mathcal H_t\)-measurable and implies
\(z_t\in\mathcal B_b\). Writing \(\mathbf1_E\) for the indicator
of an event \(E\), we obtain from~\eqref{eq:budget}
\begin{align*}
 \Pr(\tau_b=t+1)
 &\le\Pr(\tau_b>t,\|\varepsilon_t\|_2>\delta_b)\\
 &=\E\!\left[\mathbf1_{\{\tau_b>t\}}
         \Pr\nolimits_t(\|\varepsilon_t\|_2>\delta_b)\right]\\
 &\le\frac{2}{K}\E\!\left[\mathbf1_{\{\tau_b>t\}}
          h_{\delta_b}(z_t)\right]\le\frac{2\bar h_b}{K}.
\end{align*}
The indicator restricts the expectation to histories for
which the uniform bound applies. Since \(z_0\in\mathcal B_b\),
the possible first-exit times give disjoint events. Hence
\begin{align*}
 \Pr\!\left(\max_{0\le t\le H_s}\|z_t\|_P>b\right)
 &=\Pr(\tau_b\le H_s)\\
 &=\sum_{t=0}^{H_s-1}\Pr(\tau_b=t+1)
 \le\frac{2H_s\bar h_b}{K}.
\end{align*}
This proves~\eqref{eq:exit} without assuming independent
errors across time. Under~\eqref{eq:sample_complexity},
the upper bound is at most \(\epsilon\), which gives
\eqref{eq:prob_guarantee}.
\end{IEEEproof}

\bibliographystyle{IEEEtran}
\bibliography{MPPI_WS}

\end{document}